\documentclass[11pt, reqno]{amsart}
\usepackage{amsfonts}
\usepackage{amssymb}
\usepackage{latexsym}
\usepackage[final]{hyperref}
\usepackage[]{enumerate}
\usepackage{verbatim}
\usepackage[english]{babel} 
\usepackage{blindtext}
\usepackage[nohyperlinks,nolist]{acronym}
\usepackage{listings}
\usepackage{multirow}
\usepackage{algorithm}
\usepackage{algpseudocode}

\algnewcommand\algorithmicparameters{\textbf{Parameters:}}
\algnewcommand\Parameters{\item[\algorithmicparameters]}

\usepackage[table]{xcolor}%
\usepackage{todonotes}

\usepackage{graphicx}       
\usepackage[utf8]{inputenc} 
\usepackage{amsmath}

\usepackage{tikz}
\usepackage{cmap}
\usepackage{ulem}
\usepackage{soul}
\usepackage{comment}
\usepackage{fancybox}
\usepackage{relsize}
\usepackage{pifont}
\usepackage{subcaption}

\renewcommand{\d}{\, \mathrm{d}}

\newcommand{\Abs}[1]{\left\vert #1 \right\vert}
\newcommand{\abs}[1]{\vert #1 \vert}

\newcommand{\norm}[1]{\left\Vert #1 \right\Vert}

\newcommand{\Innerprod}[2]{\left\langle \, #1 , #2 \, \right\rangle}

\DeclareMathOperator{\diag}{diag}

\DeclareMathOperator{\re}{Re}

\DeclareMathOperator{\grad}{grad}
\DeclareMathOperator{\Proj}{Proj}

\DeclareMathOperator{\Prec}{Prec}

\DeclareMathOperator{\St}{St}

\DeclareMathOperator{\Spec}{Spec}

\newtheorem{lemma}{Lemma}

\theoremstyle{definition}

\theoremstyle{remark}
\newtheorem{remark}{Remark}

\usepackage{graphicx} 

\newcommand{\vampyr}{\texttt{VAMPyR}}

\newcommand{\mrcpp}{\texttt{MRCPP}}
\newcommand{\mrchem}{\texttt{MRChem}}

\begin{acronym}
\acro{CASSCF}{complete active space self-consistent field}
\acro{DFT}{density functional theory}
\acro{DIIS}{direct inversion in the iterative subspace}
\acro{GTO}{Gaussian Type Orbital}
\acro{KAIN}{Krylov-accelerated inexact Newton}
\acro{MRA}{multiresolution analysis}
\acro{NS}{non-standard}
\acro{ROHF}{restricted open-shell Hartree-Fock}
\acro{SAD}{superposition of atomic densities}
\acro{SCF}{self-consistent field}
\acro{LLL}{lowest Landau level}
\acro{NLS}{non-linear Schr\"odinger}
\end{acronym}

\title
[Magnetic field in Hartree-Fock theory]
{On multiresolution of Hartree-Fock theory in strong magnetic fields}

\author[Dinvay]{Evgueni Dinvay}

\email{ evgueni.dinvay@uit.no }

\address
{
    Department of Chemistry
    \\
    UiT The Arctic University of Norway
    \\
    PO Box 6050 Langnes
    \\
    N-9037 Tromsø
    \\
    Norway
}

\date{} 


\begin{document}

\begin{abstract}
I present a multiwavelet study of Hartree-Fock theory in strong magnetic fields.
Working in the diamagnetic Sobolev space,
I factorize the Mehler kernel into separable operators
and correct the metric exactly on the lowest Landau level.
Riemannian conjugate gradients in this metric converge for helium up to $B = 500$ atomic units.
\end{abstract}

\maketitle
\section{Introduction}
\setcounter{equation}{0}

In a magnetic field $\mathbf{B}$ with the vector potential $\mathbf{A}$
the kinetic energy of an electron has the form
\[
    T_{\text{mag}}
    =
    \frac 1{2m_e}
    \left(
        -i \hbar \nabla + \frac {|e|}c \mathbf A
    \right)^2
    .
\]
In the atomic units with the magnetic field measured in
\[
    B_{\text{unit}}
    =
    \frac{m_e^2|e|^3c}{\hbar^3}
\]
the kinetic energy has the form
\begin{equation}
\label{T_magnetic}
    T_{\text{mag}}
    =
    -
    \frac 12
    \left(
        \nabla + i \mathbf A
    \right)^2
    .
\end{equation}
Together with a nuclear potential $V_{\text{nuc}}$ of a molecule
the one-electron Hamiltonian is defined by
\(
    h
    =
    T_{\text{mag}}
    +
    V_{\text{nuc}}
    .
\)
It enters a Hartree-Fock energy functional
$\mathcal E(\phi) = \mathcal E(\phi_1, \ldots, \phi_N)$
as a sum of one-body integrals
\(
    ( \phi_n |h| \phi_n )
    ,
\)
where I adopt the standard chemical notations \cite{Szabo_Ostlund}.

In most practical applications magnetic fields are weak.
Indeed,
\(
    B_{\text{unit}}
    \approx
    2.35 \times 10^9 \mathrm G
\)
or the same in SI units
\(
    B_{\text{unit}}
    \approx
    2.35 \times 10^5 \mathrm T
    .
\)
It is the characteristic magnetic field at which the electron cyclotron energy
becomes comparable to the Hartree energy scale.
Most laboratory magnetic fields $\Abs{\mathbf B} \ll B_{\text{unit}}$,
though they span an enormous range:
from the Earth's field, around \(10^{-5}\,\mathrm T\),
to destructive flux-compression experiments, which can reach several thousand tesla.
The strongest quasi-static magnetic fields generated in laboratory experiments
using explosive flux compression have reached
approximately \(2.8\times10^3\) T \cite{Takeyama2026}.
Much higher transient fields, exceeding \(3\times10^4\) T,
have also been generated in laser-plasma experiments \cite{Tatarakis2002}.
So one has at most $0.01$--$0.1$ of $B_{\text{unit}}$,
while NMR can reach up to $10^{-4} B_{\text{unit}}$.
In other words,
experimentally accessible magnetic fields
are generally small compared with the atomic unit of magnetic field.
Consequently, for non-degenerate,
compact molecular ground states with sufficiently large excitation gaps,
the magnetic-field dependence of the ground-state energy
and orbitals can often be described accurately
using perturbation theory and linear response methods.
Nevertheless, near-degeneracies, open-shell configurations
and spatially extended electronic states may require a fully self-consistent treatment.

In a perturbative approach one can approximate the kinetic energy resolvent
\begin{equation}
\label{R_magnetic}
    R_{\text{mag}}
    =
    R_{\text{mag}}(\lambda)
    =
    R(T_{\text{mag}}, \lambda)
    =
    (T_{\text{mag}} - \lambda)^{-1}
\end{equation}
by using the first two terms of Born-Neumann series
\begin{equation*}
    R_{\text{mag}}
    =
    \sum_{n = 0}^{\infty}
    (
        R_{\text{non}}(T_{\text{non}} - T_{\text{mag}})
    )^n
    R_{\text{non}}
    ,
\end{equation*}
where the non-magnetic kinetic energy and its resolvent are defined by
\begin{equation}
\label{R_non_magnetic}
    R_{\text{non}}(\lambda)
    =
    (T_{\text{non}} - \lambda)^{-1}
    , \quad
    T_{\text{non}}
    =
    - \frac{\Delta}{2}
    .
\end{equation}
This is relevant to multiresolution quantum
chemistry \cite{Harrison_Fann_Yanai_Gan_Beylkin2004}
thanks to the numerical heat semigroup representation
\begin{equation}
\label{R_non_magnetic_approximation}
    R_{\text{non}}(\lambda)
    \approx
    \sum_n
    c_n
    e^{ - t_n T_{\text{non}} }
\end{equation}
introduced in \cite{Harrison_Fann_Yanai_Beylkin2003}.
This approximation allows one to split the variables $x_1, x_2, x_3$,
while its precision can be controlled in practice
\cite{Frediani_Fossgaard_Fla_Ruud, Harrison_Fann_Yanai_Beylkin2003}.
Therefore,
\ac{SCF} with multiwavelet discretization is often regarded
as a method in a complete basis set limit:
it provides orbitals and energies with a controllable
numerical error \cite{Bischoff2019}.
I point out that $R_{\text{non}}(\lambda)$ naturally appears
in the Lagrangian formulation of Hartree-Fock theory,
in the absence of external fields,
with $\lambda$ being the matrix of orbital energies.
At convergence $\lambda$ is negative-definite.
I am not aware of a precise mathematical statement for this fact
in the case of the Hartree-Fock equations.
However, it is a well known fact for closely related equations
with local nonlinearities \cite{Mandel2019_thesis}.
Notice that by orbitals, I always mean the occupied orbitals.

Strong magnetic fields are detected on neutron stars \cite{Kaspi_Beloborodov2017}.
The first attempt to use the multiresolution approach in the presence
of a strong homogeneous magnetic field was made in \cite{Bischoff2020}.
A benchmark work \cite{Farhaz_Bischoff_Blaschke_Stopkowicz2025} followed.
A serious numerical obstacle is that the orbital energies $\lambda$ become
positive and so $R_{\text{non}}(\lambda)$ is no longer defined.
A second numerical obstacle is the stiffness of the problem.
By stiff I mean the upper part of the spectrum
of the (preconditioned) Hessian of $\mathcal E$,
and by soft its lower end,
formed by the near-threshold and the \ac{LLL} modes.
Convergence slows down with the ratio of the two.
The stiff part is unbounded
when the metric does not match the energy space.
This is the case for orbitals viewed in the $H^1$ Sobolev space,
$L^2$ functions $\phi$ with finite kinetic energy form
\(
    ( \phi | T_{\text{non}} | \phi )
    ,
\)
which is related to the use of $R_{\text{non}}(\lambda)$ in the first place.
This motivated filtering
in \cite{Bischoff2020, Farhaz_Bischoff_Blaschke_Stopkowicz2025}.
The softness becomes severe due to the smallness of the spectral gap
between $\lambda$ and the \ac{LLL} energy $B/2$,
where $B = \abs{\mathbf{B}}$.

An obvious solution would be to work with
the magnetic kinetic energy resolvent \eqref{R_magnetic} directly.
This is also meaningful for orbitals
\(
    \phi \in H^1_{\text{mag}}
\)
that I refer to as the magnetic Sobolev space,
$L^2$ functions $\phi$ with finite kinetic energy form
\(
    ( \phi | T_{\text{mag}} | \phi )
    .
\)
For the homogeneous magnetic field in the symmetric gauge
\begin{equation}
    \mathbf{A}
    =
    \frac 12 \mathbf{B} \times x
    , \quad
    \mathbf{B} = (0, 0, B)^T
    , \quad
    B = \text{const} > 0
    ,
\end{equation}
the magnetic kinetic energy resolvent is an integral operator
with the following kernel,
where $\omega = B/2$ and $x_{\perp} = (x_1, x_2)$,
\begin{equation}
\label{R_magnetic_kernel}
    R_{\text{mag}}(\lambda)(x, y)
    =
    e^{i \Phi(x, y)}
    \int_0^{\infty}
    \frac
    {\omega}
    {2 \pi \sinh (\omega t)}
    \,
    \frac
    {1}
    {\sqrt{2 \pi t}}
    \exp
    \left(
        \lambda t
        -
        \frac{\omega \coth (\omega t)}{2}
        \abs{x_{\perp} - y_{\perp}}^2
        -
        \frac{(x_3 - y_3)^2}{2t}
    \right)
    \d t
    .
\end{equation}
Importantly,
it is well defined for all $\lambda < B/2$.
The Peierls phase,
which is the line integral of $-\mathbf A$
along the straight segment from $y$ to $x$,
\begin{equation}
\label{Peierls_phase}
    \Phi(x, y)
    =
    -
    \int_y^x
    \mathbf A \cdot d \ell
    =
    \omega
    \left(
        x_1 y_2 - x_2 y_1
    \right)
    ,
\end{equation}
is mixing all coordinates $x_j, y_k$ together,
making it difficult for a direct usage of \eqref{R_magnetic_kernel}
in the multiwavelet framework.
Interestingly,
the $t$-integral in \eqref{R_magnetic_kernel} is not a problem
and can be easily represented in the form \eqref{R_non_magnetic_approximation}.
Moreover, in the limit $B \to 0$ one recovers
the kernel of \eqref{R_non_magnetic}
\begin{equation}
\label{Yukawa_kernel}
    R_{\text{non}}(\lambda)(x, y)
    =
    \int_0^{\infty}
    \frac
    {1}
    {(2 \pi t)^{3/2}}
    \exp
    \left(
        \lambda t
        -
        \frac{\abs{x - y}^2}{2t}
    \right)
    \d t
    =
    \frac
    {
        e^{- \sqrt{-2 \lambda} \abs{x - y} }
    }
    {
        2 \pi \abs{x - y}
    }
    ,
\end{equation}
that is the standard Yukawa kernel, as expected.
Discretization of the $t$-integral in \eqref{Yukawa_kernel}
leading to the representation \eqref{R_non_magnetic_approximation}
is done in \cite{Harrison_Fann_Yanai_Beylkin2003}.
Its generalization to
the $t$-integral in \eqref{R_magnetic_kernel} is straightforward.
As was said, because of the phase $e^{i \Phi(x, y)}$
the resolvent $R_{\text{mag}}$ does not reduce directly
to the separable form \eqref{R_non_magnetic_approximation};
a separable representation requires a further factorization.
The importance of the Peierls phase \eqref{Peierls_phase}
is well known and it partially inspired the introduction
of London atomic orbitals \cite{Tellgren_Soncini_Helgaker2008}
into non-perturbative \textit{ab initio} calculations.

An alternative is to regard the problem in the diamagnetic Sobolev space
\(
    H^1_{\text{dia}}
    =
    H^1
    \cap
    L^2 \left( \abs{\mathbf A}^2 dx \right)
\)
associated with the kinetic energy
\begin{equation}
\label{T_diamagnetic}
    T_{\text{dia}}
    =
    -
    \frac {\Delta}2
    +
    \frac {\abs{\mathbf A}^2}2
    .
\end{equation}
and the corresponding resolvent
\begin{equation}
\label{R_diamagnetic}
    R_{\text{dia}}(\lambda)
    =
    (T_{\text{dia}} - \lambda)^{-1}
    .
\end{equation}
The diamagnetic potential $\abs{\mathbf A}^2/2$
coincides with the 2D isotropic harmonic oscillator with the frequency $\omega = B/2$.
Indeed, recalling that
the magnetic field points in the positive direction
of the third Cartesian coordinate,
one easily derives
\[
    \abs{\mathbf A}^2
    =
    B^2 \rho^2/4
    =
    \omega^2 \left( x_1^2 + x_2^2 \right)
    .
\]
The electron dynamics splits into
oscillation along $x_1, x_2$ and free movement along $x_3$ axes,
resulting in the continuous spectrum
\(
    \Spec T_{\text{dia}}
    =
    [B/2, \infty)
    .
\)
Therefore,
the diamagnetic resolvent
\(
    R_{\text{dia}}(\lambda)
\)
is well defined for any $\lambda < B/2$.
Moreover,
it is an integral operator with the kernel
\begin{equation}
\label{R_diamagnetic_kernel}
\begin{aligned}
    R_{\text{dia}}(\lambda)(x, y)
    =
    {} &
    \int_0^{\infty}
    \frac
    {\omega}
    {2 \pi \sinh (\omega t)}
    \,
    \frac
    {1}
    {\sqrt{2 \pi t}}
    \exp
    \left(
        \lambda t
        -
        \frac{(x_3 - y_3)^2}{2t}
    \right)
    \\
    &
    \times
    \exp
    \left(
        -
        \frac
        {
            \omega
            \left(
                \left(
                    \abs{x_{\perp}}^2 + \abs{y_{\perp}}^2
                \right)
                \cosh (\omega t)
                -
                2 x_{\perp} \cdot y_{\perp}
            \right)
        }
        {2 \sinh (\omega t)}
    \right)
    \d t
    ,
\end{aligned}
\end{equation}
that I refer to as the Mehler kernel.
In its exact form this kernel mixes variables as well.
However,
it is possible to factorize it into a $t$-integral of anisotropic heat operators
accompanied by multiplications.
It can be further approximated numerically in multiwavelets.

The use of $R_{\text{dia}}(\lambda)$ allows one to work with orbital energies
$\lambda < B/2$.
It also helps to reduce the stiffness of the problem,
since the angular momentum operator
\(
    L_3 = - i(x_1 \partial_2 - x_2 \partial_1)
    ,
\)
appearing in
\[
    T_{\text{mag}}
    =
    T_{\text{dia}}
    +
    \frac B2 L_3
    ,
\]
is subordinate to $T_{\text{dia}}$.
I use a conjugate gradient descent
algorithm \cite{Dinvay2026gradient_descent_hartree_fock}
on the Stiefel manifold of orthonormal orbitals
with the metric
\begin{equation}
\label{Mehler_metric}
    g(u, v)
    =
    \re
    \Innerprod{u}{\left( T_{\text{dia}} + c \right) v}
    , \quad
    c > 0
    ,
\end{equation}
whose Riesz map is the Mehler resolvent $R_{\text{dia}}(-c)$.
A step-size is chosen adaptively by the backtracking line-search.
Close to the convergence the line-search is affected significantly
by the numerical noise,
and so one switches to \ac{KAIN} procedure \cite{Harrison_KAIN}.
In case \ac{KAIN} returns the orbital vector $\phi$
with an energy increase, it is rejected.
Then one returns back to backtracking
and adds its result to the \ac{KAIN} history.
In order to reduce the softness
the gradient is preconditioned by the Mehler resolvent
corrected on the lowest Landau level.
This constitutes the first method in use in this work.

A second approach considered below is to introduce the Landau correction
directly into the metric.
In other words,
the orbital manifold is equipped with the metric
\begin{equation}
\label{Landau_metric}
    g(u, v)
    =
    \re
    \Innerprod{u}{\mathcal P^{-1} v}
\end{equation}
equivalent to \eqref{Mehler_metric},
but with the Riesz map
\begin{equation}
\label{LLL_preconditioner}
    \mathcal P
    =
    \mathcal P(-c)
    =
    \Pi_0^{(x_1, x_2)}
    \otimes
    R_{\text{non}}^{(x_3)}
    \left( - c - \frac B2 \right)
    +
    Q_0
    R_{\text{dia}}(-c)
    Q_0
    , \quad
    Q_0
    =
    1 - \Pi_0^{(x_1, x_2)} \otimes 1
    .
\end{equation}
Here
\(
    \Pi_0^{(x_1, x_2)}
\)
is the orthogonal projection onto the span of
\(
    \chi_m(x_1, x_2)
    ,
\)
\(
    \chi_m \propto (x_1 - i x_2)^m e^{- B \rho^2 / 4}
    ,
\)
$m = 0, \ldots, m_{\max}$,
the lowest Landau level states of $T_{\text{mag}}$ with the energy $B/2$,
and
\(
    R_{\text{non}}^{(x_3)}(\lambda)
    =
    \left( - \partial_3^2/2 - \lambda \right)^{-1}
\)
is the resolvent of the one-dimensional kinetic term along $x_3$ axis.
In other words,
the first term is the exact inverse of $T_{\text{mag}} + c$
on the range of $\Pi_0^{(x_1, x_2)} \otimes 1$.
The number $m_{\max}$ is chosen adaptively.
Both terms of \eqref{LLL_preconditioner} are representable in multiwavelets.
The energies reported in this work are obtained with the second approach;
the first one is compared with it for moderate fields.

While I was preparing this work for publication,
a new manuscript appeared \cite{Harutyunyan_Bischoff2026}
deserving special attention.
They managed to factorize the expression \eqref{R_magnetic_kernel},
which leads to a separable numerical representation,
and so is applicable in multiwavelets.
In addition, they factorized \eqref{R_diamagnetic_kernel},
so my work overlaps with theirs here.
They minimize $\mathcal E(\phi)$ by \ac{SCF}
with \ac{KAIN} acceleration \cite{Harrison_KAIN}.

\section{Multiresolution of the Mehler metric}
\setcounter{equation}{0}

\subsection{Function spaces}

The natural energy space of the kinetic energy $T_{\text{mag}}$ is the magnetic Sobolev space
\[
    H^1_{\text{mag}}
    =
    \left\{
        u \in L^2(\mathbb R^3)
        :
        (\nabla + i \mathbf A) u \in L^2(\mathbb R^3)
    \right\}
    .
\]
The form domain of the diamagnetic kinetic energy \eqref{T_diamagnetic} is
\[
    H^1_{\text{dia}}
    =
    H^1(\mathbb R^3)
    \cap
    L^2 \left( \rho^2 \d x \right)
    .
\]
The two spaces are related by the following bound,
which is the reason for choosing $T_{\text{dia}}$ in the metric.
\begin{lemma}
\label{T_mag_bound}
For every $u \in H^1_{\text{dia}}$
\[
    0
    \leqslant
    \Innerprod{u}{T_{\text{mag}} u}
    \leqslant
    2 \Innerprod{u}{T_{\text{dia}} u}
    .
\]
Both inequalities are sharp.
\end{lemma}
\begin{proof}
Since $\operatorname{div} \mathbf A = 0$, one has
$\mathbf A \cdot (-i \nabla) = (B/2) L_3$ and therefore
\[
    T_{\text{dia}}
    \pm
    \frac B2 L_3
    =
    \frac 12
    \left( -i \nabla \pm \mathbf A \right)^2
    \geqslant
    0
    .
\]
Hence
\(
    \abs{ (B/2) \Innerprod{u}{L_3 u} }
    \leqslant
    \Innerprod{u}{T_{\text{dia}} u}
    ,
\)
which is the claim, since $T_{\text{mag}} = T_{\text{dia}} + (B/2) L_3$.
Both operators split into a transverse part and $-\partial_3^2 / 2$.
On the transverse plane
$T_{\text{dia}}$ has the eigenvalues
$\omega (2 n + \abs{m} + 1)$
with $n = 0, 1, \ldots$ and $m \in \mathbb Z$,
where $L_3 = -m$ on the eigenfunctions,
and $T_{\text{mag}}$ has the eigenvalues
$\omega (2 n + \abs{m} - m + 1)$
on the same functions.
The ratio of the two tends to $0$ as $m \to +\infty$
and to $2$ as $m \to -\infty$.
\end{proof}
It follows that $H^1_{\text{dia}} \subset H^1_{\text{mag}}$,
since
\(
    \norm{ (\nabla + i \mathbf A) u }_{L^2}^2
    =
    2 \Innerprod{u}{T_{\text{mag}} u}
    \leqslant
    4 \Innerprod{u}{T_{\text{dia}} u}
    .
\)
For $c > 0$ the metric \eqref{Mehler_metric}
is the square of the norm
\(
    g(u, u)
    =
    \norm{ \nabla u }_{L^2}^2 / 2
    +
    B^2 \norm{ \rho u }_{L^2}^2 / 8
    +
    c \norm{ u }_{L^2}^2
    ,
\)
so $H^1_{\text{dia}}$ with $g$ is a Hilbert space
and the kinetic energy is bounded in it uniformly in $B$.
In other words,
the paramagnetic term $(B/2) L_3$ does not make the problem stiff.
The lower bound is approached on the co-rotating rings,
$m \to +\infty$ with $n$ fixed,
where the ratio $T_{\text{mag}} / T_{\text{dia}}$ equals $(2n + 1) / (2n + m + 1)$.
These are the soft modes.
For the lowest Landau level $n = 0$ they are the states $\chi_m$,
which the correction \eqref{LLL_preconditioner} treats exactly.

The inclusion $H^1_{\text{dia}} \subset H^1_{\text{mag}}$ is strict.
Indeed,
let $\chi_m$ be the normalized lowest Landau level states in $L^2(\mathbb R^2)$.
Then
\(
    \norm{ \rho \chi_m }_{L^2}^2
    =
    2 (m + 1) / B
    ,
\)
and the function
\(
    \varphi
    =
    \sum_{m = 0}^{\infty}
    (m + 1)^{-1} \chi_m(x_1, x_2) f(x_3)
\)
with a fixed $f \in H^1(\mathbb R)$
has a finite kinetic energy
$\Innerprod{\varphi}{T_{\text{mag}} \varphi}$,
but $\norm{ \rho \varphi }_{L^2} = \infty$.
So the energy is not coercive in $H^1_{\text{dia}}$
and minimization over $H^1_{\text{dia}}$ needs a further justification,
which is outside of the scope of current manuscript.
However, it is known that $H^1_{\text{dia}}$ is dense in $H^1_{\text{mag}}$,
since the smooth functions of compact support belong to $H^1_{\text{dia}}$
and are dense in $H^1_{\text{mag}}$.
Therefore, by the following remark it seems natural to search for a minimizer 
in $H^1_{\text{dia}}$.
\begin{remark}
\label{regularity_remark}
Let $\{ \varphi_i \}$ be a solution of the Hartree-Fock equations
with all occupied orbital energies $\varepsilon_i < B/2$.
I expect that every $\varphi_i$ decays exponentially, in particular $\varphi_i \in H^1_{\text{dia}}$.
The idea is that the essential spectrum of the Fock operator is $[B/2, \infty)$,
since the Coulomb terms decay and the exchange term is relatively compact \cite{Avron_Herbst_Simon1978},
and then Agmon-type estimates give the decay of eigenfunctions
with eigenvalues below the essential spectrum.
The decay across the field is Gaussian \cite{Erdos1996}.
I check the assumption $\varepsilon_i < B/2$ numerically
for every computed state.
A rigorous analysis of the existence of minimizers is not given here.
Atoms in strong magnetic fields are studied in \cite{Lieb_Solovej_Yngvason1994}.
\end{remark}

\subsection{Factorization of the Mehler kernel}

Recall that $\omega = B/2$.
Since
\[
    \left( \abs{x_{\perp}}^2 + \abs{y_{\perp}}^2 \right) \cosh (\omega t)
    -
    2 x_{\perp} \cdot y_{\perp}
    =
    \left( \abs{x_{\perp}}^2 + \abs{y_{\perp}}^2 \right)
    \left( \cosh (\omega t) - 1 \right)
    +
    \abs{x_{\perp} - y_{\perp}}^2
    ,
\]
the kernel \eqref{R_diamagnetic_kernel} takes the form
\begin{equation}
\label{R_diamagnetic_factorized}
    R_{\text{dia}}(\lambda)(x, y)
    =
    \int_0^{\infty}
    e^{\lambda t}
    \,
    w_t(x_{\perp})
    \,
    G_t(x - y)
    \,
    w_t(y_{\perp})
    \d t
    ,
\end{equation}
with the Gaussian weights and the anisotropic Gaussians
\begin{equation}
\label{Mehler_weights_gaussians}
\begin{aligned}
    w_t(x_{\perp})
    &
    =
    \exp
    \left(
        - \gamma_t \abs{x_{\perp}}^2
    \right)
    , \quad
    \gamma_t
    =
    \frac {\omega}{2}
    \tanh
    \frac {\omega t}{2}
    ,
    \\
    G_t(x)
    &
    =
    \frac
    {\omega}
    {2 \pi \sinh (\omega t)}
    \exp
    \left(
        -
        \frac {\omega \abs{x_{\perp}}^2}{2 \sinh (\omega t)}
    \right)
    \frac {1}{\sqrt{2 \pi t}}
    \exp
    \left(
        -
        \frac {x_3^2}{2t}
    \right)
    .
\end{aligned}
\end{equation}
In other words,
$e^{- t T_{\text{dia}}}$ is the multiplication by $w_t$,
followed by the convolution with $G_t$,
followed by the multiplication by $w_t$ again,
and $R_{\text{dia}}(\lambda)$ is the Laplace transform of this semigroup.
Every $G_t$ is separable in $x_1, x_2, x_3$,
and so is every $w_t$.
Therefore \eqref{R_diamagnetic_factorized}
has the same structure as \eqref{R_non_magnetic_approximation},
which is a sum of separable Gaussian convolutions,
with the Gaussian multiplications added.
When $B \to 0$,
one has $\gamma_t \to 0$,
$\omega / (2 \pi \sinh (\omega t)) \to 1 / (2 \pi t)$
and $\omega \abs{x_{\perp}}^2 / (2 \sinh (\omega t)) \to \abs{x_{\perp}}^2 / (2t)$.
Hence \eqref{R_diamagnetic_factorized} turns into the integral in \eqref{Yukawa_kernel}.

\subsection{Discretization}

I discretize the $t$-integral in \eqref{R_diamagnetic_factorized}
by the trapezoid rule in the variable $s$ defined by
\(
    t = e^{-2s} / 2
    ,
\)
that is the same variable as in the bound state Helmholtz kernel
\cite{Harrison_Fann_Yanai_Beylkin2003}.
Denote $t_s = e^{-2s} / 2$.
Then
\begin{equation}
\label{Mehler_BSH_integral}
\begin{aligned}
    R_{\text{dia}}(\lambda)(x, y)
    =
    {} &
    \frac {1}{\pi^{3/2}}
    \int_{-\infty}^{\infty}
    e^{s + \lambda t_s}
    \,
    \frac {\omega t_s}{\sinh (\omega t_s)}
    \,
    w_{t_s}(x_{\perp})
    \,
    w_{t_s}(y_{\perp})
    \\
    &
    \cdot
    \exp
    \left(
        -
        \frac {\omega \abs{x_{\perp} - y_{\perp}}^2}{2 \sinh (\omega t_s)}
        -
        e^{2s} (x_3 - y_3)^2
    \right)
    \d s
    .
\end{aligned}
\end{equation}
For $B = 0$ the factor $\omega t_s / \sinh (\omega t_s)$ equals $1$,
the weights equal $1$,
the exponent across the field becomes $e^{2s} \abs{x_{\perp} - y_{\perp}}^2$,
and \eqref{Mehler_BSH_integral} is exactly the bound state Helmholtz integral
for $e^{- \sqrt{-2\lambda} \abs{x - y}} / (2 \pi \abs{x - y})$.
Therefore for small $B$ the quadrature is the one of the Helmholtz kernel,
with the step $h$ given by
\(
    1 / h = 0.20 - 0.47 \log_{10} \epsilon
\)
for the relative precision $\epsilon$ \cite{Harrison_Fann_Yanai_Beylkin2003}.\footnote{%
The printed formula in \cite{Harrison_Fann_Yanai_Beylkin2003} has the sign $+0.47$,
which gives a negative step.
I regard this as a typo.
The rule with the minus sign is the one implemented in \mrcpp{}.}
The field changes the range of the lattice at the lower end.
For $s \to -\infty$,
that is for large $t$,
the factor $\omega t_s / \sinh (\omega t_s)$ is of order $t_s e^{- \omega t_s}$
and the integrand in \eqref{Mehler_BSH_integral} decays like
\[
    e^{-s}
    \exp
    \left(
        -
        \frac
        {
            \left( B - 2 \lambda \right)
            e^{-2s}
        }
        {4}
    \right)
    .
\]
Compared with the field-free case
the number $-2\lambda$ is replaced by $B - 2 \lambda$.
This is twice the distance $B/2 - \lambda$ from $\lambda$ to the bottom of the spectrum of $T_{\text{dia}}$,
and so the lower end of the lattice is placed according to $B - 2 \lambda$.
The upper end is determined by the smallest length scale of the multiresolution analysis
and does not depend on the field.
The weights $w_{t_s}$,
the Gaussians and the factor $\omega t_s / \sinh (\omega t_s)$ depend on $B$ and $s$ only,
whereas $\lambda$ enters only the scalar factor $e^{\lambda t_s}$.
Consequently the terms of the quadrature are built once for given $B$ and $\epsilon$,
with the lower end of the lattice set by the smallest value of $B - 2\lambda$ in use,
and are reused for every larger value.
Altogether,
\[
    R_{\text{dia}}(\lambda)
    \approx
    \sum_k
    \beta_k
    \,
    w_k
    \,
    C_k
    \,
    w_k
    ,
\]
where $w_k$ is the multiplication by the Gaussian weight,
$C_k$ is a separable Gaussian convolution,
and $\beta_k$ contains $e^{\lambda t_{s_k}}$ and the quadrature coefficient.
Every term is applied as a multiplication, a convolution and a multiplication.
It is important that every term keeps its own weight.
Indeed,
the part $B^2 \norm{ \rho u }^2 / 8$ of the norm $g(u, u)$ comes from the small times,
since $\gamma_t \approx \omega^2 t / 4$ for small $t$ and
for a function concentrated near the radius $\rho_0$
\[
    \int_0^{\infty}
    e^{-ct}
    e^{-2 \gamma_t \rho_0^2}
    \d t
    \approx
    \frac
    {1}
    {c + B^2 \rho_0^2 / 8}
    .
\]
Replacing these weights by $1$ loses this part of the norm
and the stiff modes return.
Replacing all of them by the weight $e^{-B \rho^2/4}$ of the limit $t \to \infty$
gives a different, exponentially weighted space.

\section{Riemannian optimization}
\setcounter{equation}{0}

\subsection{Energy and the manifold of orbitals}

The variational approach in quantum chemistry
is a formulation of the ground state problem of a molecular system as minimization
of the Hamiltonian expectation value subject to normalization of the wave function.
In practice, it is simplified as the orbital optimization problem:
\begin{equation}
\label{orbital_optimization_problem}
    \text{minimize }
    \,
    \mathcal E(\phi)
    \,
    \text{ with the orthonormal orbital vector }
    \,
    \phi
    =
    (\phi_1, \ldots, \phi_N)^T
    .
\end{equation}
In general,
the orbitals $\phi_j$ depend on three spatial coordinates and one spin coordinate,
making a total of four variables.
In this work I focus on a restricted setting of the spatial
orbitals $\phi_j(x_1, x_2, x_3)$ which are complex-valued square-integrable functions.
The orthonormality constraint mentioned in \eqref{orbital_optimization_problem} reads as
\begin{equation}
\label{orthonormality_constraint}
    \Innerprod{\phi_i}{\phi_j}_{L^2_{\mathbb C}}
    =
    \int \overline{\phi_i} \phi_j
    =
    \delta_{ij}
    , \quad
    \text{ for }
    \,
    i, j = 1, \ldots, N.
\end{equation}
Such simplification is considered to be a good model for closed-shell molecules,
associated with the restricted singlet Hartree-Fock energy
\begin{equation}
\label{hartree_fock_energy}
    \mathcal E_{\text{sing}}(\phi)
    =
    2
    \sum_{i = 1}^N
    (i |h| i)
    +
    \sum_{i, j = 1}^N
    (
        2
        (ii|jj)
        -
        (ij|ji)
    )
    +
    E_{nn}
    .
\end{equation}
For large magnetic fields
it is more realistic to consider
high spin models corresponding to the energy
\begin{equation}
\label{high_spin_hartree_fock_energy}
    \mathcal E_{\text{high}}(\phi)
    =
    \sum_{i = 1}^N
    (i |h| i)
    +
    \frac 12
    \sum_{i, j = 1}^N
    (
        (ii|jj)
        -
        (ij|ji)
    )
    -
    \frac{NB}2
    +
    E_{nn}
    .
\end{equation}
The energy functional $\mathcal E(\phi)$ stands
either for \eqref{hartree_fock_energy} or for \eqref{high_spin_hartree_fock_energy},
where
\begin{equation*}
    (i |h| j)
    =
    \frac 12
    \re
    \Innerprod
    {(\nabla + i \mathbf A) \phi_i}
    {(\nabla + i \mathbf A) \phi_j}
    _{L^2_{\mathbb C}}
    +
    \re
    \Innerprod{V_{\text{nuc}} \phi_i}{\phi_j}_{L^2_{\mathbb C}}
\end{equation*}
is a one-body integral
and
\begin{equation*}
    (ij|kl)
    =
    \re
    \Innerprod{J \left( \phi_i \overline{\phi_j} \right)}{\overline{\phi_k} \phi_l}_{L^2_{\mathbb C}}
    =
    \re
    \int
    \frac{\overline{\phi_i(x)} \phi_j(x) \overline{\phi_k(y)} \phi_l(y)}{|x - y|}
    dxdy
\end{equation*}
is a two-body integral.

The space of square integrable functions
\(
    L^2_{\mathbb C}\left( \mathbb R^3 \right)
\)
admits a natural inner product defined in \eqref{orthonormality_constraint}.
However, this inner product is not suitable for optimization,
since the complex differentiability is too strong and cannot be used for determining extrema.
Therefore, on the function set
\(
    L^2_{\mathbb C}\left( \mathbb R^3 \right)
\)
I restrict to a real linear structure
and define the inner product
\begin{equation}
\label{real_L2_product}
    \Innerprod{\phi}{\psi}_{L^2}
    =
    \Innerprod{\phi}{\psi}_{L^2_{\mathbb R}}
    =
    \re \Innerprod{\phi}{\psi}_{L^2_{\mathbb C}}
    =
    \sum_{j = 1}^N \re \Innerprod{\phi_j}{\psi_j}_{L^2_{\mathbb C}}
    =
    \sum_{j = 1}^N \re \int \overline{\phi_j} \psi_j
    .
\end{equation}
While orbitals are in general complex valued functions,
a linear combination $\alpha \phi + \beta \psi$ in $L^2_{\mathbb R}$
is allowed provided both scalars $\alpha$ and $\beta$ are real.
This turns $L^2_{\mathbb R}$ into a real Hilbert space.
Similarly, the diamagnetic Sobolev space $H^1_{\text{dia}} \left( \mathbb R^3 \right)$
is the real Hilbert space defined by the inner product
\begin{equation}
\label{Sobolev_inner_product}
    \Innerprod{\varphi}{\psi}_{H^1_{\text{dia}}}
    =
    (\varphi |T_{\text{dia}} + c| \psi)
    .
\end{equation}

The energy functional $\mathcal E$ is $H^1_{\text{dia}}$-differentiable.
For the example of singlet state,
one can compute its derivative
\begin{equation}
\label{derivative_E}
    d \mathcal E_{\text{sing}}(\phi)(\delta \phi)
    =
    4
    \sum_{i = 1}^N
    (i |h| \delta i)
    +
    4
    \sum_{i, j = 1}^N
    (
        2
        (ii|j \delta j)
        -
        (ij|\delta j i)
    )
\end{equation}
at an arbitrary orbital vector $\delta \phi$.
Formally,
the Euclidean $L^2$-gradient
\(
    \grad_{L^2} \mathcal E(\phi)
\)
consists of the following components
\[
    \left( \grad_{L^2} \mathcal E_{\text{sing}}(\phi) \right)_i
    =
    4
    T_{\text{mag}} \phi_i
    +
    4
    V_{\text{nuc}} \phi_i
    +
    4
    \sum_{j = 1}^N
    \left(
        2
        J \left( |\phi_j|^2 \right)
        \phi_i
        -
        J \left( \overline{\phi_j} \phi_i \right)
        \phi_j
    \right)
\]
for singlet,
where the right hand side can be regarded as $4 F_{\text{sing}}(\phi) \phi_i$,
and
\[
    \left( \grad_{L^2} \mathcal E_{\text{high}}(\phi) \right)_i
    =
    2 T_{\text{mag}} \phi_i
    +
    2
    V_{\text{nuc}} \phi_i
    +
    2
    \sum_{j = 1}^N
    \left(
        J \left( |\phi_j|^2 \right)
        \phi_i
        -
        J \left( \overline{\phi_j} \phi_i \right)
        \phi_j
    \right)
\]
for high spin,
where the right hand side can be regarded as $2 F_{\text{high}}(\phi) \phi_i$.
In order to obtain the Euclidean gradient $\nabla \mathcal E(\phi)$
in the Mehler metric,
one applies $R_{\text{dia}} = R_{\text{dia}}(-c)$ to 
\(
    \grad_{L^2} \mathcal E(\phi)
    .
\)
Therefore,
\[
    \nabla \mathcal E_{\text{sing}}(\phi)
    =
    4
    \phi
    +
    4R_{\text{dia}}
    \left(
        (\omega L_3 - c) \phi
        +
        V_{\text{sing}} (\phi)
    \right)
\]
for singlet,
and
\[
    \nabla \mathcal E_{\text{high}}(\phi)
    =
    2
    \phi
    +
    2R_{\text{dia}}
    \left(
        (\omega L_3 - c) \phi
        +
        V_{\text{high}} (\phi)
    \right)
\]
for high spin.

Projecting it to the tangent space $T_{\phi}$ at $\phi \in \St(N)$,
$\grad \mathcal E(\phi) = \Proj_{\phi} \nabla \mathcal E(\phi)$,
one obtains the Riemannian gradient of
the Hartree-Fock energy functional.
The orbitals are complex,
so I introduce two complex matrices
\(
    G_{ij} = \Innerprod{\phi_j}{R_{\text{dia}} \phi_i}_{L^2_{\mathbb C}}
\)
and
\(
    C_{ij} = \Innerprod{\phi_j}{u_i}_{L^2_{\mathbb C}}
\)
with
\(
    u
    =
    \nabla \mathcal E(\phi)
    .
\)
The matrix $G$ is Hermitian and positive definite,
since $R$ is self-adjoint and positive.
The projection is reduced to solving a Sylvester equation for
a Hermitian $N \times N$ matrix $A$:
\begin{equation}
\label{sylvester_equation}
    AG + GA = C + C^*
    .
\end{equation}
There are numerical linear algebra libraries
providing routines for solving the Sylvester equation.
In this particular Hermitian case,
the matrix $A$ can be found as
\(
    A = U Y U^*
    ,
\)
where the unitary transformation $U$ is diagonalizing $G = U \Lambda_G U^*$,
so that $\Lambda_G = \diag (\lambda_1, \ldots, \lambda_N)$ with $\lambda_i > 0$,
and
\[
    Y_{ij} = \frac{ S_{ij} }{ \lambda_i + \lambda_j }
    , \quad
    S = U^* \left( C + C^* \right) U
    .
\]
Then the projection can be found by
\begin{equation}
\label{projection}
    \Proj_{\phi} u
    =
    u
    -
    A(u, \phi) R_{\text{dia}} \phi
    , \quad
    \text{ for }
    \,
    u \in H^1_{\text{dia}}
    .
\end{equation}

\subsection{Preconditioning with the lowest Landau level correction}
\label{section_Preconditioning_with_the_lowest_Landau_level_correction}

The tangent vector $\delta \phi = - \grad \mathcal E(\phi)$
points in the steepest decrease of $\mathcal E(\phi)$ at $\phi$.
It is usually more advantageous not to follow the steepest direction.
A common approach is to invert either the Hessian or an operator
imitating Hessian and precondition the gradient by it.
The angular momentum $L_3$ cannot be neglected this time,
and it is accounted in the preconditioner as follows.
Let the projection matrix
\(
    A = A ( \nabla \mathcal E(\phi), \phi )
    .
\)
It depends on the model under consideration, of course.
We are interested in the inversion of
\[
    T_{\text{eff(strong)}}
    =
    \left \{
    \begin{aligned}
        4
        +
        4 R_{\text{dia}}
        (\omega L_3 - c)
        -
        A R_{\text{dia}}
        \\
        2
        +
        2 R_{\text{dia}}
        (\omega L_3 - c)
        -
        A R_{\text{dia}}
    \end{aligned}
    \right.
\]
representing an effective kinetic energy operator
in the Mehler metric,
for the singlet and the high spin states, respectively.
It is straightforward to derive its inverse
\[
    T_{\text{eff(strong)}}^{-1}
    =
    \left \{
    \begin{aligned}
        \frac 14
        \left(
            1
            +
            R_{\text{mag}}
            \left( \frac A4 \right)
            \left( c + \frac A4 - \omega L_3 \right)
        \right)
        \\
        \frac 12
        \left(
            1
            +
            R_{\text{mag}}
            \left( \frac A2 \right)
            \left( c + \frac A2 - \omega L_3 \right)
        \right)
    \end{aligned}
    \right.
    ,
\]
where by the resolvent evaluated at matrix $A/\varkappa$ it is meant
\(
    R_{\text{mag}}
    \left( A/\varkappa \right)
    =
    U_A
    R_{\text{mag}}
    \left( \Lambda_A/\varkappa \right)
    U_A^*
\)
with the diagonalization
\(
    A = U_A \Lambda_A U_A^*
    .
\)
The matrix operators standing in each of these two expressions commute.
Indeed, it is enough to show that $R_{\text{mag}}(\lambda)$
and $L_3$ commute,
which is equivalent to the fact that $T_{\text{mag}}$ and $L_3$ commute.
The latter follows from commutation of $T_{\text{dia}}$ and $L_3$,
which straightforward to check.
In particular,
$L_3$ commutes with the spectral projections of $T_{\text{mag}}$,
and so the following preconditioners are Hermitian.
In this work I approximate $R_{\text{mag}}(\lambda)$,
with $\lambda$ staying for the eigenvalues of either $A/4$ or $A/2$,
by
\[
    R_{\text{mag}}(\lambda)
    \approx
    \Pi_0^{(x_1, x_2)}
    \otimes
    R_{\text{non}}^{(x_3)}
    \left( \lambda - \omega \right)
    .
\]
This idea comes from the consideration
of its spectral decomposition.
Indeed,
\(
    R_{\text{mag}}(\lambda)
\)
can be computed via the Laplace transform
of the semigroup $e^{-tT_{\text{mag}}}$ as
\begin{multline*}
    R_{\text{mag}}(\lambda)
    =
    \int_0^{\infty}
    e^{t(\lambda - T_{\text{mag}})}
    dt
    =
    \int_0^{\infty}
    e^{t(\lambda - T_{\text{mag}}^{\perp})}
    e^{ t\partial_3^2/2 }
    dt
    =
    \sum_{n = 0}^{\infty}
    \Pi_n^{(x_1, x_2)}
    \int_0^{\infty}
    e^{t(\lambda - E_n)}
    e^{ t\partial_3^2/2 }
    dt
    \\
    =
    \sum_{n = 0}^{\infty}
    \Pi_n^{(x_1, x_2)}
    \int_0^{\infty}
    e^{t \left( \lambda - E_n + \partial_3^2/2 \right) }
    dt
    =
    \sum_{n = 0}^{\infty}
    \Pi_n^{(x_1, x_2)}
    \otimes
    R_{\text{non}}^{(x_3)}
    \left( \lambda - E_n \right)
    ,
\end{multline*}
where $E_n = (2n + 1)\omega$ are the Landau energy levels
corresponding to the transverse kinetic part
\(
    T_{\text{mag}}^{\perp}
    .
\)
Furthermore,
this series is cut with the remainder
taken as in \eqref{LLL_preconditioner}.
More precisely,
the preconditioner is defined by the formula
\begin{equation*}
    \Prec_{\phi}
    =
    \Proj_{\phi}
    \left(
        \sum_{n = 0}^M
        \Pi_n
        T_{\text{eff(strong)}}^{-1}
        +
        Q_M
        T_{\text{eff(weak)}}^{-1}
        Q_M
    \right)
\end{equation*}
where ${M}$ should be normally chosen either 0 or 1.
Here $T_{\text{eff(strong)}}^{-1}$ is given above.
The weak part comes from the assumption of weak $L_3$,
which makes a better remainder for smaller fields.
In other words,
in the remainder the angular momentum is neglected
and the corresponding effective kinetic energy has the form
\[
    T_{\text{eff(weak)}}
    =
    \left \{
    \begin{aligned}
        4
        -
        4
        c
        R_{\text{dia}}
        -
        A R_{\text{dia}}
        \\
        2
        -
        2
        c
        R_{\text{dia}}
        -
        A R_{\text{dia}}
    \end{aligned}
    \right.
    .
\]
It has the following inverse
\[
    T_{\text{eff(weak)}}^{-1}
    =
    \left \{
    \begin{aligned}
        \frac 14
        \left(
            1
            +
            R_{\text{dia}}
            \left( \frac A4 \right)
            \left( c + \frac A4 \right)
        \right)
        \\
        \frac 12
        \left(
            1
            +
            R_{\text{dia}}
            \left( \frac A2 \right)
            \left( c + \frac A2 \right)
        \right)
    \end{aligned}
    \right.
\]
for singlet and high spin, respectively.
Noticing
\[
    \Pi_n^{(x_1, x_2)}
    R_{\text{mag}}(\lambda)
    =
    \Pi_n^{(x_1, x_2)}
    \otimes
    R_{\text{non}}^{(x_3)}
    \left( \lambda - (2n + 1)\omega \right)
\]
one can rewrite the preconditioner in the form
\begin{equation*}
    \Prec_{\phi}
    =
    \Proj_{\phi}
    T_{\text{eff}}^{-1}
    ,
\end{equation*}
where
\begin{equation*}
    T_{\text{eff}}^{-1}
    =
    \left \{
    \begin{aligned}
        \frac 14
        +
        \frac 14
        \sum_{n = 0}^{M}
        \Pi_n^{(x_1, x_2)}
        \otimes
        R_{\text{non}}^{(x_3)}
        \left( \frac A4 - E_n \right)
        \left( c + \frac A4 - \omega L_3 \right)
        +
        \frac 14
        Q_{M}
        R_{\text{dia}}
        \left( \frac A4 \right)
        \left( c + \frac A4 \right)
        Q_{M}
        \\
        \frac 12
        +
        \frac 12
        \sum_{n = 0}^{M}
        \Pi_n^{(x_1, x_2)}
        \otimes
        R_{\text{non}}^{(x_3)}
        \left( \frac A2 - E_n \right)
        \left( c + \frac A2 - \omega L_3 \right)
        +
        \frac 12
        Q_{M}
        R_{\text{dia}}
        \left( \frac A2 \right)
        \left( c + \frac A2 \right)
        Q_{M}
    \end{aligned}
    \right.
\end{equation*}
with the energy levels $E_n = (2n + 1)\omega$.
The descent direction
$- \Prec_{\phi} \grad \mathcal E(\phi)$
is considered to be optimal.
Note that the preconditioner $\Prec_{\phi}$ is orbital dependent.
I point out that away from the converged orbitals
the eigenvalues of $A$ might approach $\omega$ too close,
or even become bigger than $\omega$,
then this preconditioner cannot be used.

Further on, I use a conjugate gradient descent
algorithm \cite{Dinvay2026gradient_descent_hartree_fock}.
In particular, for a retraction $\mathcal R$
the following L{\"o}wdin orthonormalization procedure
\begin{equation}
\label{lowdin_retraction}
    \mathcal R_{\phi}(\delta \phi)
    =
    C^{-1/2}(\phi + \delta \phi)
    , \quad
    \delta \phi \in T_{\phi}
\end{equation}
is used,
where $C = C(\psi, \psi)$ is the overlap matrix of the orbital vector
$\psi = \phi + \delta \phi$.
Recall that L{\"o}wdin transformation provides the closest
point on the Stiefel manifold $\St(N)$
in $L^2$-metric \cite{Carlson_Keller}.
Optionally,
close to convergence \ac{KAIN} is used instead of backtracking.

It is instructive to simplify the expression for
\(
    T_{\text{eff}}^{-1}
    \grad \mathcal E(\phi)
    .
\)
One focuses on the singlet state with ${M} = 0$.
Firstly, notice the resolvent identities
\[
    R_{\text{dia}}
    \left( \frac A4 \right)
    \left( c + \frac A4 \right)
    R_{\text{dia}}
    \left( - c \right)
    =
    R_{\text{dia}}
    \left( \frac A4 \right)
    -
    R_{\text{dia}}
    \left( - c \right)
\]
and
\[
    R_{\text{mag}}
    \left( \frac A4 \right)
    \left( c + \frac A4 - \omega L_3 \right)
    R_{\text{dia}}
    \left( - c \right)
    =
    R_{\text{mag}}
    \left( \frac A4 \right)
    -
    R_{\text{dia}}
    \left( - c \right)
    .
\]
Now expanding the expression for
\(
    T_{\text{eff}}^{-1}
    \grad \mathcal E(\phi)
\)
and substituting these resolvent identities one obtains
\[
    \Prec_{\phi} \grad \mathcal E(\phi)
    =
    \Proj_{\phi}
    \left(
        \Pi_0
        R_{\text{non}}^{(x_3)}
        \left( \frac A4 - \omega \right)
        +
        Q_0
        R_{\text{dia}}
        \left( \frac A4 \right)
        Q_0
    \right)
    \left( F(\phi) \phi - \frac A4 \phi  \right)
    .
\]
Thus we have
\begin{equation}
\label{preconditioned_gradient}
    \Prec_{\phi} \grad \mathcal E(\phi)
    =
    \Proj_{\phi}
    \mathcal P
    \left( \frac A4 \right)
    \left( F(\phi) \phi - \frac A4 \phi  \right)
    ,
\end{equation}
where $\mathcal P$ is defined in \eqref{LLL_preconditioner}.
It vanishes at a solution of the Hartree-Fock equations,
where $A/4$ coincides with the matrix of the orbital energies.

\subsection{Implementation of the lowest Landau level correction}

The normalized lowest Landau level states in $L^2(\mathbb R^2)$ are
\begin{equation}
\label{LLL_states}
    \chi_m(x_1, x_2)
    =
    \left(
        \frac
        {\omega^{m + 1}}
        {\pi \, m!}
    \right)^{1/2}
    (x_1 - i x_2)^m
    e^{- \omega \rho^2 / 2}
    , \quad
    m = 0, 1, \ldots
    ,
\end{equation}
with $L_3 \chi_m = -m \chi_m$.
They are eigenfunctions of the transverse parts of both kinetic operators,
with the eigenvalue $\omega$ for $T_{\text{mag}}$
and $\omega (m + 1)$ for $T_{\text{dia}}$.
The projection $\Pi_0^{(x_1, x_2)}$ is truncated to $m \leqslant m_{\max}$.
For $\lambda < 0$ the one-dimensional resolvent is the convolution with
\[
    R_{\text{non}}^{(x_3)}(\lambda)(x_3, y_3)
    =
    \frac
    {e^{- \sqrt{-2 \lambda} \, \abs{x_3 - y_3}}}
    {\sqrt{-2 \lambda}}
    .
\]
Let
\[
    c_m(u)(x_3)
    =
    \int_{\mathbb R^2}
    \overline{\chi_m(x_1, x_2)}
    \,
    u(x_1, x_2, x_3)
    \d x_1 \d x_2
\]
be the partial inner products, so that $c_m(L_3 u) = -m \, c_m(u)$.
Since $R_{\text{dia}}(-c)$ commutes with $\Pi_0^{(x_1, x_2)} \otimes 1$,
it acts on $\chi_m \otimes c_m$ as $R_{\text{non}}^{(x_3)}(-c - \omega(m + 1))$,
and the identity
\[
    R_{\text{non}}^{(x_3)}(-c - \omega)
    =
    \left(
        1 + \omega m \, R_{\text{non}}^{(x_3)}(-c - \omega)
    \right)
    R_{\text{non}}^{(x_3)}(-c - \omega (m + 1))
\]
turns \eqref{LLL_preconditioner} into
\begin{equation}
\label{LLL_preconditioner_applied}
    \mathcal P \varphi
    =
    u
    +
    \omega
    \sum_{m = 1}^{m_{\max}}
    m \,
    \chi_m(x_1, x_2)
    \left(
        R_{\text{non}}^{(x_3)}( - c - \omega )
        c_m(u)
    \right)(x_3)
    , \quad
    u = R_{\text{dia}}(-c) \varphi
    .
\end{equation}
This is the factor $c + \lambda - \omega L_3$ of $T_{\text{eff(strong)}}^{-1}$
at $\lambda = -c$, acting as $\omega m$ on $\chi_m$;
in particular the term $m = 0$ vanishes.
The form \eqref{LLL_preconditioner_applied} needs one application of $R_{\text{dia}}(-c)$,
which is required for $Q_0$ anyway,
and the coefficients are taken of the smooth function $u$ rather than of $\varphi$,
which may have nuclear cusps.
The functions $\chi_m$ are two-dimensional multiwavelet trees
and $c_m(u)$ are one-dimensional ones,
so no three-dimensional tree $\chi_m \otimes f$ is built separately;
the sum in \eqref{LLL_preconditioner_applied} is formed directly as one three-dimensional tree.
The operations needed are a partial inner product of a three-dimensional tree with a two-dimensional one,
a one-dimensional convolution,
and an outer sum of two-dimensional and one-dimensional trees.
They are new operations in \mrcpp{} \cite{Wind_Bjorgve_Brakestad_Gerez_Jensen_DiRemigio_Frediani2023},
which I implemented for this work.

The number $m_{\max}$ is chosen from the weights
\(
    \norm{ c_m(\phi_i) }_{L^2}^2
\)
of the normalized orbitals.
Let $b(m)$ be the sum of the weights with indices in $(m, m + 10]$.
I take the first $m$ such that
either $b(m) < 100 \, \epsilon^2$ and $b(m + 10) > b(m) / 2$,
that is the weights are small and no longer decrease,
or the sum of all the weights with larger indices is less than $\epsilon^2$.
Then I add a margin, $4$ at the start and $2$ later,
and limit the result by $m_{\text{lim}}$,
where $\epsilon$ is the relative precision of the multiwavelet representation.
I use $m_{\text{lim}} = 30$ unless stated otherwise.
The truncation depends on the gauge origin:
a state centred at the distance $d$ from the field axis
has its \ac{LLL} weight near $m \approx \omega d^2$.

\subsection{Gradient descent in the Landau metric}
\label{section_Gradient_descent_in_the_Landau_metric}

Let $\varkappa = 4$ for singlet, and $\varkappa = 2$ for high spin.
The orbital dependent preconditioner is defined only
if the eigenvalues of $A / \varkappa$ stay below $\omega$,
and it changes from one iteration to the next.
Freezing $A / \varkappa$ at the scalar $-c$ removes both problems:
by \eqref{preconditioned_gradient}
the preconditioner becomes $\mathcal P = \mathcal P(-c)$
defined in \eqref{LLL_preconditioner},
which is fixed, and I use it as the Riesz map of the metric \eqref{Landau_metric}.
Since $\Pi_0^{(x_1, x_2)} \otimes 1$ commutes with $T_{\text{mag}}$ and $T_{\text{dia}}$,
\[
    \mathcal P^{-1}
    =
    \Pi_0^{(x_1, x_2)} \left( T_{\text{mag}} + c \right)
    +
    Q_0 \left( T_{\text{dia}} + c \right) Q_0
    ,
\]
so $\mathcal P$ is self-adjoint and positive definite,
and the metric is the magnetic one on the \ac{LLL}
and the Mehler metric \eqref{Mehler_metric} on its orthogonal complement,
where the magnetic one is replaced by the zeroth order term of the Born-Neumann series.
This choice affects only the speed of convergence and not the minimizer,
since the gradient below is the exact Riemannian gradient of $\mathcal E$ in this metric.

The gradient of $\mathcal E$ in this metric is the orthogonal projection,
with respect to $g$ given in \eqref{Landau_metric},
of $\mathcal P F (\phi) \phi$ onto the tangent space of $\St(N)$.
Explicitly,
\begin{equation}
\label{Riemannian_gradient}
    \grad \mathcal E (\phi)
    =
    \varkappa \,
    \mathcal P
    \left( F(\phi) \phi - S \phi \right)
    ,
\end{equation}
where $S$ is solving the Sylvester equation \eqref{sylvester_equation},
but with the new matrices
\(
    G_{ij} = \Innerprod{\phi_j}{\mathcal P \phi_i}_{L^2_{\mathbb C}}
\)
and
\(
    C_{ij} = \Innerprod{\phi_j}{(\mathcal P F (\phi) \phi)_i}_{L^2_{\mathbb C}}
    .
\)
At a solution of the Hartree-Fock equations $S$
coincides with the matrix of the orbital energies,
elsewhere they are different, of course.
Since the step size is chosen by the line search,
I work with the scaled gradient $\mathcal G(\phi) = \varkappa^{-1} \grad \mathcal E(\phi)$,
so that
\(
    \mathrm d \mathcal E(\phi)(\delta \phi)
    =
    \varkappa \, g(\mathcal G(\phi), \delta \phi)
    .
\)

Compared with \eqref{preconditioned_gradient},
the matrices $A / \varkappa$ and $S$ are the multipliers of two tangent projections
and both tend to the matrix of the orbital energies,
so the essential difference is the shift.
The orbital dependent preconditioner uses $\mu = A / \varkappa$,
the current estimate of the orbital energies,
which is a Newton-like choice and accurate near the minimum.
But its eigenvalues approach $\omega$,
so the kernels decay slowly along the field, the multiwavelet trees grow,
and the numerical noise of the residual is amplified by up to $(\omega - \mu)^{-1}$.
The fixed shift keeps the distance $\omega + c$ to the threshold
and keeps the metric the same from one iteration to the next.

I use the Polak--Ribi\`ere conjugate gradient method
with the L\"owdin retraction \eqref{lowdin_retraction}
and the backtracking line search with the Armijo condition \cite{Dinvay2026gradient_descent_hartree_fock}.
With $\mathcal G_k = \mathcal G(\phi^{(k)})$ the search direction is
\[
    D_k
    =
    - \mathcal G_k
    +
    \beta_k \mathcal T_k D_{k - 1}
    , \quad
    \beta_k
    =
    \max
    \left\{
        0
        ,
        \frac
        {
            g \left( \mathcal G_k, \mathcal G_k - \mathcal T_k \mathcal G_{k - 1} \right)
        }
        {
            g \left( \mathcal G_{k - 1}, \mathcal G_{k - 1} \right)
        }
    \right\}
    ,
\]
where $\mathcal T_k$ is the $g$-orthogonal projection onto $T_{\phi^{(k)}}$,
the same projection as in \eqref{Riemannian_gradient}.
The iteration restarts with $D_k = - \mathcal G_k$
if $g(\mathcal G_k, \mathcal T_k \mathcal G_{k - 1}) > 0.2 \, g(\mathcal G_k, \mathcal G_k)$
or if $D_k$ is not a descent direction.
A metric that changes from one iteration to the next destroys the conjugacy of the directions,
so I change its two parameters, $c$ and $m_{\max}$, only at a restart.
The occupied orbital energies $\varepsilon_i$ are the eigenvalues of the matrix
$\Innerprod{\phi_i}{F \phi_j}$,
and $\varepsilon_{\max}$ is the largest of them.
The constant is
\[
    c
    =
    \max
    \left\{
        c_{\min}
        ,
        \frac B2 - \varepsilon_{\max}
    \right\}
    +
    \delta
    , \quad
    c_{\min} = \delta = 0.1
    ,
\]
computed from the current orbital energies,
so $c$ is of the order of the distance
to the threshold $\omega$ and always $c \geqslant 0.2$.
It is updated only if it changes by more than $0.1\,\%$.
The number $m_{\max}$ is set at the start from the guess
by the rule above with the margin $4$ instead of $2$,
and at a restart it is raised if the rule asks for more.
It is never lowered, and it is raised at most once during a run,
unless stated otherwise.

\subsection{KAIN acceleration and stopping rules}

After $5$ conjugate gradient iterations I switch to \ac{KAIN} \cite{Harrison_KAIN}.
At the current $\phi$ the residual is
\[
    f
    =
    \mathcal R_{\phi}( - \mathcal G(\phi) )
    -
    \phi
    ,
\]
the steepest descent step in the metric $g$ with the unit step size.
The \ac{KAIN} subspace,
of dimension at most $5$,
is built from the previous iterates and residuals,
and the new iterate is $\mathcal R_{\phi}(\delta \phi)$,
where $\delta \phi$ is the \ac{KAIN} update computed from $f$.
There is no line search.
If the energy of the new iterate is not larger than the current one,
it is accepted
and the conjugate gradient direction is reset.
Otherwise the newest entry is removed from the \ac{KAIN} subspace,
and one steepest descent step with the line search is made instead.
The parameters $c$ and $m_{\max}$ are not changed in this step.

I stop the iteration by two rules.
Let $\epsilon$ be the relative precision of the multiwavelet representation
and
\[
    \tau_{E}
    =
    0.1 \,
    \epsilon
    \max
    \left\{
        1
        ,
        \frac {\abs{\mathcal E}}{N}
    \right\}
    .
\]
\begin{enumerate}
\item[(a)]
The line search does not find a lower energy along the search direction,
and the update $\norm{ \phi^{(k + 1)} - \phi^{(k)} }$ at the first trial step is smaller than $10 \, \epsilon$.
\item[(b)]
Between two successive accepted iterations
\[
    \abs{ \mathcal E(\phi^{(k + 1)}) - \mathcal E(\phi^{(k)}) }
    <
    \tau_E
    , \quad
    g \left( \mathcal G_k, \mathcal G_k \right)
    <
    0.1 \, \tau_E
    .
\]
\end{enumerate}
Since $\mathrm d \mathcal E(\phi)[- \mathcal G(\phi)] = - \varkappa \, g(\mathcal G(\phi), \mathcal G(\phi))$,
the second condition in (b) bounds the decrease predicted for a unit gradient step.
It is needed because with a fixed metric the energy may change slowly
long before the minimum is reached.
If the line search fails with a larger update,
or the direction is not a descent direction,
the run is reported as stalled and not as converged.
Every run reports the rule that stopped it.

\subsection{Initial guess}

I use three kinds of guess.
\begin{itemize}
\item
The core guess consists of atom-centred orbitals.
It is used for weak fields.
\item
The lowest Landau level guess is
$\phi_i(x) = \chi_{m_i}(x_1 - a_1, x_2 - a_2) f_i(x_3)$,
where $(a_1, a_2)$ is the projection of the centre of the nuclear charge
onto the plane perpendicular to the field.
The angular momenta $m_i$ and the one-dimensional functions $f_i$ are chosen by the aufbau principle
from the lowest eigenfunctions of the problems
\[
    -
    \frac 12 f''(x_3)
    +
    V_m(x_3) f(x_3)
    =
    \varepsilon f(x_3)
    , \quad
    V_m(x_3)
    =
    \int_{\mathbb R^2}
    \abs{\chi_m(x_1 - a_1, x_2 - a_2)}^2
    V_{\text{nuc}}(x_1, x_2, x_3)
    \d x_1 \d x_2
    ,
\]
with the Coulomb singularity of $V_{\text{nuc}}$ softened.
\item
The mixed guess is for molecules with core electrons.
A shell with the principal quantum number $p$ of an atom with the nuclear charge $Z$ stays atomic
if $Z_{\text{eff}}^2 / (2 p^2) > \omega$,
where $Z_{\text{eff}}$ is the effective charge by the Slater rules.
The remaining orbitals are lowest Landau level states
in the field of the nuclear charges screened by the core electrons.
The two blocks are orthonormalized separately,
core orbitals first.
\end{itemize}
The orbital energies of a guess may lie above $\omega$;
the iteration does not need them below,
and I check $\varepsilon_i < \omega$ for every converged state (Remark~\ref{regularity_remark}).

\section{Numerical results}
\setcounter{equation}{0}

I made the calculations with
the Python package \vampyr{} described in \cite{Bjorgve_2024_vampyr},
which uses the C++ library
\mrcpp{} \cite{Wind_Bjorgve_Brakestad_Gerez_Jensen_DiRemigio_Frediani2023} featuring multiresolution techniques.
The multiwavelet order is $7$ in the box $[-16, 16]^3$,
and the relative precision is $\epsilon = 10^{-5}$ unless stated otherwise.
The magnetic field $B$ is along the third axis;
in the molecules it is perpendicular to the bond,
except for H$_2$ with the bond parallel to the field.
All energies are in hartree.
Every energy comes from the Landau metric
(Section~\ref{section_Gradient_descent_in_the_Landau_metric})
with $c$ and $m_{\max}$ chosen there,
conjugate gradient iterations followed by \ac{KAIN} (some of the runs and restarts ($^{r}$) were made without \ac{KAIN}),
and the stopping rules (a) and (b).
A few runs were restarted from saved orbitals;
they are marked by $^{r}$ in the tables, and for them the iteration count is that of the restart.
The guess is chosen automatically:
the core guess for weak fields;
for H, H$_2$ and He the lowest Landau level guess from $B \geqslant 5$ (closed shell) or $B \geqslant 0.5$ (fully polarized), and the core guess below;
the mixed guess otherwise (LiH, H$_2$He, H$_2$Be).
I use two spin models:
the singlet model (s), and the fully polarized model (t for He and H$_2$, hs for the molecules with more electrons),
in which all spins are aligned;
the energies include the spin Zeeman term.
The energies at $B = 0$ in the captions were computed with \mrchem{} \cite{Wind_Bjorgve_Brakestad_Gerez_Jensen_DiRemigio_Frediani2023} at the same geometries.

\begin{table}[ht]
\centering
\small
\begin{tabular}{r l l l r}
\hline
$B$ & $E$ & reference & $E - E_{\text{ref}}$ & iterations \\
\hline
\multicolumn{5}{l}{helium, singlet (s)} \\
1 & -2.68888381 & -2.688885 & $+1.2 \cdot 10^{-6}$ & 6 \\
2 & -2.28914397 & -2.289145 & $+1.0 \cdot 10^{-6}$ & 8 \\
5 & -0.53244457 & -0.532445 & $+4.3 \cdot 10^{-7}$ & 8 \\
10 & 3.11063491 & 3.110634 & $+9.1 \cdot 10^{-7}$ & 8 \\
20 & 11.31961070 & 11.319608 & $+2.7 \cdot 10^{-6}$ & 8 \\
50 & 38.14390755 & 38.14390 & $+7.6 \cdot 10^{-6}$ & 13 \\
100 & 85.00419578 & 85.00416 & $+3.6 \cdot 10^{-5}$ & 13 \\
200 & 181.10642061 & 181.10639 & $+3.1 \cdot 10^{-5}$ & 22 \\
500 & 474.58475872 & -- & -- & 36 \\
\hline
\multicolumn{5}{l}{helium, triplet (t)} \\
1 & -2.95968743 & -2.959690 & $+2.6 \cdot 10^{-6}$ & 10 \\
2 & -3.50205068 & -3.502051 & $+3.2 \cdot 10^{-7}$ & 9 \\
5 & -4.61725106 & -4.617251 & $-6.0 \cdot 10^{-8}$ & 9 \\
10 & -5.82951253 & -5.829513 & $+4.7 \cdot 10^{-7}$ & 10 \\
20 & -7.42770222 & -7.427704 & $+1.8 \cdot 10^{-6}$ & 12 \\
50 & -10.26448813 & -10.264493 & $+4.9 \cdot 10^{-6}$ & 13 \\
100 & -13.07663246 & -13.07665 & $+1.8 \cdot 10^{-5}$ & 19 \\
200 & -16.57889365$^{\dagger}$$^{r}$ & -16.57908 & $+1.9 \cdot 10^{-4}$ & 15 \\
\hline
\end{tabular}
\caption{Helium. The reference for $B > 0$ is Ivanov and Schmelcher \cite{Ivanov_Schmelcher2000}.
The triplet is $1s2p_{-1}$.
At $B = 0$ the energies are $-2.861680$ ($1s^2$) and $-2.174236$ ($1s2s\,{}^3S$).
At $B = 200$ the singlet is the order $10$ value, and the triplet is the order $10$ run restarted from the order $7$ orbitals ($^{r}$), which stopped by rule (a) with the energy still falling ($\dagger$).
There is no reference for the singlet at $B = 500$. The iterations of the $B = 200$ triplet are those of the restart.}
\label{table_energies_helium}
\end{table}

\subsection{Energies}

Tables~\ref{table_energies_helium} and~\ref{table_energies_h2par} give the energy, the reference value, their difference
and the number of iterations;
Tables~\ref{table_energies_h2perp}--\ref{table_energies_h2be} give the energy and the number of iterations, as there is no reference.
The mark $\dagger$ denotes the energy of an unconverged iterate,
which is an upper bound of the minimum.

For $1 \leqslant B \leqslant 100$ the helium energies differ from the reference
by $4.3 \cdot 10^{-7}$ to $3.6 \cdot 10^{-5}$ (singlet) and by $6.0 \cdot 10^{-8}$ to $1.8 \cdot 10^{-5}$ (triplet),
and the differences grow with the field.
From $B = 1$ on the triplet lies below the singlet, as in the reference.

\begin{table}[ht]
\centering
\small
\begin{tabular}{r l l l r}
\hline
$B$ & $E$ & reference & $E - E_{\text{ref}}$ & iterations \\
\hline
\multicolumn{5}{l}{singlet (s)} \\
1 & -0.83836726 & -0.83836812 & $+8.6 \cdot 10^{-7}$ & 8 \\
5 & 2.03264098 & 2.03264081 & $+1.7 \cdot 10^{-7}$ & 8 \\
\hline
\multicolumn{5}{l}{triplet (t)} \\
1 & -1.46934268 & -1.46934316 & $+4.8 \cdot 10^{-7}$ & 8 \\
5 & -2.58148446 & -2.58148431 & $-1.5 \cdot 10^{-7}$ & 9 \\
\hline
\end{tabular}
\caption{H$_2$ at $R = 1.4$ with the bond parallel to the field.
The reference is the finite element unrestricted Hartree--Fock limit of Lehtola, Dimitrova and Sundholm \cite{Lehtola_Dimitrova_Sundholm2020}.
The triplet at $B = 1$ is the state found with the lowest Landau level guess.
At $B = 0$ the energies are $-1.133630$ (singlet) and $-0.778510$ (triplet).}
\label{table_energies_h2par}
\end{table}

The parallel H$_2$ energies are within $8.6 \cdot 10^{-7}$ of the reference.

\begin{table}[ht]
\centering
\small
\begin{tabular}{r l r}
\hline
$B$ & $E$ & iterations \\
\hline
\multicolumn{3}{l}{singlet (s)} \\
1 & -0.79861580 & 9 \\
2 & -0.12816346 & 10 \\
5 & 2.39791294 & 14 \\
10 & 6.91315807 & 20 \\
20 & 16.19928994 & 41 \\
\hline
\multicolumn{3}{l}{triplet (t)} \\
1 & -1.58802142 & 11 \\
2 & -2.03213247 & 11 \\
5 & -2.76819551 & 15 \\
10 & -3.49053222 & 24 \\
20 & -4.42564944 & 62 \\
\hline
\end{tabular}
\caption{H$_2$ at $R = 1.4$ with the bond perpendicular to the field.
There is no reference.
At $B = 0$ the energies are $-1.133630$ (singlet) and $-0.778510$ (triplet).}
\label{table_energies_h2perp}
\end{table}

For the perpendicular H$_2$ at $B = 50$ the runs stopped with the energy still falling:
$45.02946171^{\dagger}$ for the singlet and $-5.48716105^{\dagger}$ for the triplet.

\begin{table}[ht]
\centering
\small
\begin{tabular}{r l r}
\hline
$B$ & $E$ & iterations \\
\hline
\multicolumn{3}{l}{singlet (s)} \\
1 & -7.50004680 & 18 \\
2 & -6.54425529 & 20 \\
5 & -2.98580432$^{r}$ & 9 \\
10 & 4.13366852$^{\dagger}$ & 65 \\
\hline
\multicolumn{3}{l}{quintet (hs)} \\
2 & -8.54990689 & 35 \\
5 & -10.95699115$^{r}$ & 20 \\
\hline
\end{tabular}
\caption{LiH at $R = 3.015$ with the bond perpendicular to the field.
The values at $B = 5$ were converged at the precision $\epsilon = 10^{-6}$ ($^{r}$).
At $B = 10$ the runs with \ac{KAIN} stopped at $4.666626$;
a run without \ac{KAIN} from the same guess passed this value
and reached the lower energy in the table, still falling ($\dagger$).
At $B = 0$ the energies are $-7.987352$ (singlet) and $-5.842962$ (quintet).}
\label{table_energies_lih}
\end{table}

\begin{table}[ht]
\centering
\small
\begin{tabular}{r l r}
\hline
$B$ & $E$ & iterations \\
\hline
\multicolumn{3}{l}{singlet (s)} \\
1 & -3.29984806 & 15 \\
2 & -2.17729525 & 21 \\
5 & 2.12904060$^{r}$ & 115 \\
10 & 10.20114342$^{\dagger}$ & 39 \\
\hline
\end{tabular}
\caption{H$_2$He. There is no reference.
The value at $B = 5$ comes from a restart ($^{r}$). The run at $B = 10$ stopped with the energy still falling ($\dagger$).
At $B = 0$ the singlet energy is $-3.581600$.}
\label{table_energies_h2he}
\end{table}

\begin{table}[ht]
\centering
\small
\begin{tabular}{r l r}
\hline
$B$ & $E$ & iterations \\
\hline
\multicolumn{3}{l}{singlet (s)} \\
1 & -15.08806588 & 33 \\
2 & -13.65037431 & 37 \\
5 & -8.49209357$^{\dagger}$ & 50 \\
\hline
\end{tabular}
\caption{H$_2$Be, linear, H--H distance 5.013, Be at the centre, the field perpendicular to the axis.
The run at $B = 5$ stopped in the line search with the energy still falling ($\dagger$).
At $B = 0$ the singlet energy is $-15.773221$.}
\label{table_energies_h2be}
\end{table}

\begin{table}[ht]
\centering
\small
\begin{tabular}{l l r r r}
\hline
case & preconditioner & iterations & $\Delta E$ & time relative \\
\hline
H$_2$ s, $B = 1$ & Landau metric & 9 & -- & 1 \\
 & no preconditioner & 18 & $+1.00 \cdot 10^{-8}$ & 1.26 \\
 & $\Pi_0$ term only & 10 & $-1.00 \cdot 10^{-8}$ & 0.79 \\
 & $M = 0$ & 14 & $0$ & 1.33 \\
 & $M = 1$ & 10 & $-1.00 \cdot 10^{-8}$ & 1.12 \\
\hline
H$_2$ s, $B = 5$ & Landau metric & 14 & -- & 1 \\
 & no preconditioner & 31 & $+6.34 \cdot 10^{-6}$ & 1.69 \\
 & $\Pi_0$ term only & 13 & $+6.00 \cdot 10^{-7}$ & 0.72 \\
 & $M = 0$ & 17 & $-1.73 \cdot 10^{-6}$ & 1.39 \\
 & $M = 1$ & 16 & $-1.46 \cdot 10^{-6}$ & 1.43 \\
\hline
He t, $B = 2$ & Landau metric & 9 & -- & 1 \\
 & no preconditioner & 15 & $+1.22 \cdot 10^{-6}$ & 1.17 \\
 & $\Pi_0$ term only & 9 & $-5.00 \cdot 10^{-8}$ & 0.81 \\
 & $M = 0$ & 10 & $-8.00 \cdot 10^{-8}$ & 1.14 \\
 & $M = 1$ & 10 & $-8.00 \cdot 10^{-8}$ & 1.23 \\
\hline
He t, $B = 5$ & Landau metric & 9 & -- & 1 \\
 & no preconditioner & 18 & $-3.00 \cdot 10^{-8}$ & 1.73 \\
 & $\Pi_0$ term only & 8 & $-3.00 \cdot 10^{-8}$ & 0.86 \\
 & $M = 0$ & 8 & $-3.00 \cdot 10^{-8}$ & 1.29 \\
 & $M = 1$ & 8 & $-3.00 \cdot 10^{-8}$ & 1.33 \\
\hline
LiH s, $B = 2$ & Landau metric & 20 & -- & 1 \\
 & no preconditioner & 43 & $+5.57 \cdot 10^{-6}$ & 1.30 \\
 & $\Pi_0$ term only & 22 & $-1.71 \cdot 10^{-6}$ & 0.79 \\
 & $M = 0$ & 27 & $-1.88 \cdot 10^{-6}$ & 1.24 \\
 & $M = 1$ & 18 & $-2.03 \cdot 10^{-6}$ & 0.83 \\
\hline
\end{tabular}
\caption{The orbital dependent preconditioner against the Landau metric.
$\Delta E$ is the energy minus the energy of the Landau metric run.
The time is relative to that run.
No preconditioner is the gradient in the Mehler metric \eqref{Mehler_metric};
``$\Pi_0$ term only'' keeps the lowest Landau level term of $T_{\text{eff(strong)}}^{-1}$ and no remainder;
$M = 0, 1$ is given in Section~\ref{section_Preconditioning_with_the_lowest_Landau_level_correction}.}
\label{table_preconditioner}
\end{table}

\subsection{The orbital dependent preconditioner}

Table~\ref{table_preconditioner} compares the Landau metric with the orbital dependent preconditioner
(Section~\ref{section_Preconditioning_with_the_lowest_Landau_level_correction}).

It reaches the same energies within a few $10^{-6}$, in iteration counts comparable to those of the Landau metric
(without a preconditioner about twice as many).
It needs $1.4$ to $4.4$ times the memory.
At $B = 5$ for H$_2$He and LiH, where the Landau metric converged, and at $B = 10$ for LiH, it ran out of memory.
The trees of $L_3$ applied to an orbital have $2$ to $8$ times the nodes of the orbital.
Limiting the shift $A / \varkappa$ below $\omega$ and freezing it between restarts did not stop the growth of the trees.

\subsection{The truncation of the lowest Landau level expansion}

For H$_2$ perpendicular to the field each nucleus is at the distance $d = 0.7$ from the field axis through the bond midpoint,
so the orbitals have large angular momenta about that axis.
I compared the limit $m_{\max} \leqslant 30$ with $m_{\max} \leqslant 60$.
For the singlet at $B = 30$ the converged energies are $25.68858568$ and $25.68850022$,
which differ by $8.5 \cdot 10^{-5}$.
At $B = 40$ they are $35.28781779$ for the limit $30$ and $35.28537805$ for the limit $60$,
which differ by $2.4 \cdot 10^{-3}$;
the run with the limit $60$ stalled and did not converge, with $m_{\max} = 23$ where the rule asked for $49$ to $53$.
So at $B = 40$ the truncation matters.
This is consistent with the mean angular momenta $-9.511$ and $-9.569$ of the two runs,
close to $\omega d^2 = 9.8$.

\subsection{Limitations}

The memory limits the strongest fields:
for helium, the singlet at $B = 1000$ and the triplet at $B = 500$ gave no result within $125$~GB.
The perpendicular H$_2$ stalled at $B = 50$ and ran out of memory at $B = 100$.
For its triplet at $B = 40$ neither limit of $m_{\max}$ gave a converged run within $58$~GB.
Rule (b) can stop on a slow descent:
for H$_2$He at $B = 5$ it first stopped at $2.13062052$, $1.58 \cdot 10^{-3}$ above the value in Table~\ref{table_energies_h2he};
and the first order $10$ triplet of helium at $B = 200$ stopped $2.5 \cdot 10^{-2}$ above the minimum.
For LiH at $B = 10$ the runs with \ac{KAIN} stopped $0.53$ above an energy reached without \ac{KAIN}.
The truncation of the lowest Landau level expansion is discussed above.
In the future I plan to replace the zeroth order Born--Neumann remainder by the Landau chain factorization of \cite{Harutyunyan_Bischoff2026}.

\vskip 0.05in
\noindent
{\bf Acknowledgments.}
{
    I would like to thank Peter Wind and Valentyn Abramov
    for the support of \mrcpp{} and \vampyr{} codes.
    The author acknowledges support from the Research Council of Norway
    through the FRIPRO grant MCRO
    (Multiconfigurational Riemannian optimization, 362199).
    I acknowledge the use of Claude Opus 5.5 (Anthropic)
    for assistance with language editing and checking of the manuscript.
    The author reviewed the outputs and takes full responsibility
    for the content of this work.
}

\bibliographystyle{abbrvurl}
\bibliography{references}

\end{document}